\documentclass[11pt]{article}
\usepackage[letterpaper,margin=0.85in]{geometry}
\usepackage{amsmath,amssymb,graphicx,booktabs,tabularx,array,caption,float,natbib,microtype,placeins}
\usepackage[colorlinks=true,linkcolor=blue,citecolor=blue,urlcolor=blue]{hyperref}
\hypersetup{pdftitle={Recoverability of Multi-Epoch Cepheid Pulsation Displacements from Sparse Radial Velocities: A Delta Cephei Case Study with VELOCE DR1},pdfauthor={Zuhoor Elahi, Wafa Gull, Christopher Sirola},pdfsubject={Cepheid radial-velocity reconstruction and multi-epoch spectroscopic displacement recovery},pdfkeywords={Cepheids, Delta Cephei, radial velocities, Baade-Wesselink method, VELOCE, pulsation}}
\usepackage[T1]{fontenc}
\usepackage{lmodern}
\usepackage{authblk}

\newcommand{\kms}{\ensuremath{\mathrm{km\,s^{-1}}}}

\newcommand{\fig}[3]{\begin{figure}[!htbp]\centering\includegraphics[width=\linewidth]{figures/#1.pdf}\caption{#2}\label{#3}\end{figure}}

\title{Recoverability of Multi-Epoch Cepheid Pulsation Displacements from Sparse Radial Velocities: A Delta Cephei Case Study with VELOCE DR1}
\author[1,2,*]{Zuhoor Elahi}
\author[1]{Wafa Gull}
\author[1]{Christopher Sirola}

\affil[1]{Department of Physics and Astronomy, University of Southern Mississippi, Hattiesburg, MS, USA}
\affil[2]{Department of Physics, University of Karachi, Karachi, Pakistan}
\affil[*]{Corresponding author: zuhoor.elahi@usm.edu}

\date{}

\begin{document}
\maketitle
\begin{abstract}
Spectroscopic displacements inferred by integrating Cepheid radial-velocity (RV) curves enter Baade--Wesselink distance determinations. Small differences between observing epochs, however, need not indicate changes in physical radius excursion. We investigate the recoverability of such differences using a historical $\delta$ Cephei reduction and conditional injection--recovery experiments based on the first VELOcities of CEpheids (VELOCE) data release. The historical case study yields a 2019-to-2015 spectroscopic displacement ratio of 1.03543, with combined-reference stress bounds of 1.02275--1.04680; the historical orbital and extraction provenance remains incompletely verified. For 31 Cepheids and 218 held-out-day folds, the median stellar RV root-mean-square error is 0.494 versus 0.969~\kms\ for a same-star template and an independently constructed principal-component comparator, respectively. On 34 supported seasonal pairs from 14 stars, same-star templates raise median stellar detection power for a 3.54\% injected displacement gain from 17.24\% to 40.43\% with day-resampled residuals, and from 18.07\% to 40.28\% under a 10-day correlated-noise stress. Only 13 template pairs (three stars) meet an exploratory dual-noise reliability gate, compared with nine local Fourier pairs (two stars). A separate donor-calibrated analysis supports 49 pairs, all in the CORALIE14 era; the three approaches share 26 pairs from 12 stars. The case-study ratio corresponds conditionally to a distance-modulus offset of 0.07561 mag if projection factor and angular excursion are fixed. The results demonstrate the utility of same-star morphology while quantifying the limited sensitivity of the available cadences to small displacement changes. Neither intrinsic radius modulation nor a physical distance change is established.
\end{abstract}

\section{Introduction}
Classical Cepheids connect stellar pulsation physics with the astronomical distance scale. During radial pulsation, changes in radius and temperature produce correlated photometric, spectroscopic and angular-diameter variations. In a Baade--Wesselink (BW) analysis, the time integral of the pulsational RV is converted to a linear radial displacement through a projection factor and compared with the angular excursion. SpectroPhoto-Interferometry of Pulsating Stars (SPIPS) extends this principle to joint modelling of several observables \citep{Merand2015}. This approach makes the relationship between the RV measurement convention, the projection factor and the photospheric radius important.

An earlier semi-empirical study by Elahi and Gull combined Johnson-$V$ photometry, HARPS-N radial velocities and published SPIPS curves to reconstruct the pulsation of $\delta$ Cephei \citep{ElahiGull2026}. The present study addresses a distinct question: how reliably can small changes in integrated spectroscopic displacement be recovered from sparse, multi-epoch RV sampling? It does not repeat that multi-observable reconstruction or claim a new detection of pulsation modulation.

Multi-epoch RV variability and its implications for BW distances are established observational concerns \citep{Anderson2014}. Line-dependent atmospheric velocities and cross-correlation extraction choices also affect the conversion from a measured RV to a photospheric displacement \citep{Nardetto2017,Borgniet2019}. Interferometric surface-brightness constraints provide complementary information \citep{Bailleul2025,Bailleul2026}, but noncontemporaneous angular and spectroscopic data cannot by themselves determine whether a historical spectroscopic difference was caused by radius variation or a change in the effective projection factor.

The VELOCE first data release (DR1) provides a large homogeneous resource for examining RV morphology and additional variability \citep{Anderson2024}. Sparse-curve reconstruction has recently advanced through photometric morphology \citep{Hocde2026} and population principal-component models \citep{Viviani2026}. The latter study reports roughly 4\% peak-to-peak RV amplitude precision from three randomly phased observations under its revised framework. Recovering a single RV amplitude and detecting a small change in an integrated displacement between two seasons are distinct statistical tasks. The latter depends on both cadences, phase registration, the reconstruction bias and the noise correlation structure.

Here we address this second task. Our objectives are to (i) define a conditional displacement scale using a historical $\delta$ Cephei comparison, (ii) evaluate same-star templates on held-out observing days against an independent population comparator, and (iii) determine the cadence-dependent power of local Fourier and same-star reconstructions under controlled injection and independent-donor stress. We do not fit a new global SPIPS solution or attempt to establish a new discovery of amplitude modulation. Our contribution is the joint evaluation of integrated displacement recovery, pair-excluded training and conditional distance-systematic thresholds.

\section{Spectroscopic displacement and physical identifiability}\label{sec:physics}
Let $\phi=\mathrm{frac}[(t-t_0)/P]$ be pulsation phase for a reference period $P$, and represent the measured velocity by
\begin{equation}
 v(\phi)=\gamma+\sum_{k=1}^{K}\{a_k\cos(2\pi k\phi)+b_k\sin(2\pi k\phi)\}.
 \label{eq:fourier}
\end{equation}
Here $\gamma$ is the phase-independent velocity and the coefficients describe the periodic part. With positive RV denoting recession and outward displacement positive, a zero-mean integrated spectroscopic curve is
\begin{equation}
 x(\phi)=-\frac{P}{2\pi}\sum_{k=1}^{K}\frac{a_k\sin(2\pi k\phi)-b_k\cos(2\pi k\phi)}{k},
 \label{eq:integral}
\end{equation}
where $P$ is in seconds for velocities in \kms. An arbitrary integration constant cancels in the peak-to-peak excursion
\begin{equation}
 D=\max_{\phi}x(\phi)-\min_{\phi}x(\phi),\qquad
 A_v=\max_{\phi}v(\phi)-\min_{\phi}v(\phi).
\end{equation}
We express $D$ in solar radii using $R_\odot=695700$ km. The factor $1/k$ in Eq.~\eqref{eq:integral} suppresses higher harmonics: a good velocity fit does not necessarily rank identically in displacement accuracy. The sign convention does not affect $D$.

For an effective phase-independent projection factor $p$ and distance $d$, the physical radius excursion is $\Delta R=pD$. The angular-diameter excursion in radians is $\Delta\theta=2pD/d$. Thus for two epochs
\begin{equation}
 \frac{d_2}{d_1}=\frac{p_2}{p_1}\frac{D_2}{D_1}\frac{\Delta\theta_1}{\Delta\theta_2}.
 \label{eq:degeneracy}
\end{equation}
If the true distance is common, spectroscopy constrains only a combination of $p$ and $\Delta\theta$. In the hypothetical reduction where $p$ and angular excursion are held fixed, the inferred modulus difference is
\begin{equation}
 \delta\mu=5\log_{10}(D_2/D_1)=\frac{5}{\ln 10}\,\ell,\qquad \ell=\ln(D_2/D_1).
 \label{eq:mu}
\end{equation}
Equation~\eqref{eq:mu} describes a conditional inference systematic, not a change in the star's distance. A phase-dependent $p$ would require a more general integral and is not inferred here.

\section{Data and sample definition}\label{sec:data}
\subsection{Historical case study}
The motivating comparison uses archived derived reductions of 2015 and 2019 $\delta$ Cephei spectroscopy, with a common reference period of 5.366531 d, SPIPS and HERMES reference morphologies, and the 2019 HARPS-N orbital-analysis context of \citet{Nardetto2024}. The latter has a published corrigendum \citep{Nardetto2024corr}. The exact corrected source table and velocity/orbit convention could not be verified against the historical inputs retained with this analysis. Consequently, we treat the archived reduction only as a conditional motivating example, not as a newly verified absolute measurement. The historical raw spectra and full original reduction scripts are not included in the available evidence.

The archived tests compare a common shape with one amplitude gain to an exploratory two-band harmonic-gain representation. HERMES reference orders 6, 8 and 12 provide morphology sensitivity. Day resampling, within-year HERMES resampling and independent orbital marginal perturbations define stress cases. The latter do not retain orbital covariance and are not posterior draws. The 2024--2025 angular-diameter comparison is noncontemporaneous with the historical spectroscopy; it therefore supplies an illustrative identifiability test rather than a direct historical radius measurement.

\subsection{VELOCE observations}
We use DR1 version 2 \citep{Anderson2024,VELOCEdata}. The release contains 422 FITS files including Cepheids and additional targets. The frozen analysis observation table contains 9624 rows and 131 stars in the primary sample. Published periods, phase origins, observation validity and use masks are retained. Observations are grouped by instrument configuration and calendar year; no seasonal pair crosses instrument configurations or the HERMES upgrade. A day is defined by the integer part of the stored time plus 0.5. A separate selection excludes flagged objects from the primary cohort; the historical $\delta$ Cephei case is not treated as an additional independent population detection. Pulsation-mode metadata were unavailable for this study and no modes are imputed.

The preselected sixth-order regularized candidate set contains 74 pairs from 40 stars, with at least 12 observing days and a maximum circular phase gap of 0.33 in each eligible season. Subsequent reference availability and registration requirements produce method-dependent subsets. In particular, the held-out RV benchmark, the target-specific injection experiment and the donor experiment are not interchangeable samples. We retain the corresponding denominators throughout.

\section{Reconstruction and validation methods}\label{sec:methods}
\subsection{Local Fourier and same-star templates}
To avoid treating multiple exposures from the same day as independent observing days, the squared fitting weight of measurement $i$ is
\begin{equation}
 w_i^2=\frac{\sigma_{i,*}^{-2}}{\sum_{j\in d(i)}\sigma_{j,*}^{-2}},\qquad
 \sigma_{i,*}=\max(\sigma_i,0.03~\mathrm{km\,s^{-1}}).
\end{equation}
The local sixth-order fit minimizes
\begin{equation}
 \sum_i w_i^2[v_i-v(\phi_i)]^2+\lambda\left(\sum_iw_i^2\right)\sum_{k=2}^{6}k^4(a_k^2+b_k^2),
 \label{eq:ridge}
\end{equation}
with fixed $\lambda=10^{-4}$ in the final experiment. The intercept and fundamental harmonic remain unpenalized. The earlier candidate selection used regularization tuning and is retained rather than reselected using the final injections. We compute excursions on a uniform 2048-point phase grid.

A pooled same-star morphology $f(\phi)$ is trained on other seasons of the same instrument era, allowing separate seasonal offsets. In the pair experiment both target seasons are excluded. Retained training seasons contain at least six days; the pooled reference requires at least 26 days, circular gap at most 0.20 and design condition number at most 30. The reference shape is fitted without a ridge penalty. A higher-order ($K=8$) simulated reference is used when the stricter 38-day requirement and numerical screen pass; otherwise $K=6$ is retained. There are 27 eighth-order and seven sixth-order pair references. For each target season the fitted model is
\begin{equation}
 v_s(\phi)=\gamma_s+g_s f(\phi+\eta_s),
 \label{eq:template}
\end{equation}
with free offset, positive gain and phase shift searched over $[-0.08,0.08]$ cycles in steps of 0.001 for the pair analysis. For fixed shape and common period, $D_2/D_1=g_2/g_1$; this equality follows from the model and is not independent evidence that real shape changes are absent. Observed nonpositive gains or boundary registration solutions exclude a pair. Simulated invalid registrations are tracked separately.

\subsection{Independent principal-component comparator}
We recover 219 published Fourier models from the DR1 FIT extensions, excluding constant offsets and nonperiodic polynomial terms. Recomputed peak-to-peak velocity and displacement amplitudes agree with the FITS header quantities to maximum relative errors of $2.14\times10^{-7}$ and $3.85\times10^{-8}$, respectively, on an 8192-point grid. Fourier coefficient vectors are zero-padded through order 19. Orthogonality on a uniform phase grid makes unstandardized coefficient-space PCA equivalent to curve-space PCA up to a common normalization. For each benchmark target its entire published model is excluded; singular-value decomposition of the remaining 218 vectors supplies six principal components. The median retained training variance is 99.23\%.

Let $\mathbf z$ be the six scores. We use independent Gaussian score priors whose means and variances are estimated with weights proportional to $\exp[-\ln^2(P_j/P)/(2\times0.35^2)]$. The prior standard deviations have a 0.05~\kms\ floor. We minimize the day-weighted residual objective plus $\sigma_{\rm eff}^2\sum_h[(z_h-m_h)/s_h]^2$, with an unpenalized offset and phase search from $-0.08$ to $+0.08$ in 0.002-cycle steps. The primary illustrative scale is $\sigma_{\rm eff}=0.5$~\kms; 0.2 and 1.0 are sensitivity settings. The same held-out days are used for both methods: phase-ordered days alternate between calibration and validation subsets, and both folds are retained when eligible. The resulting 218 folds cover 31 stars. Boundary PCA fits are retained and counted. The comparison uses published phases and masks retrospectively, and the small displacement-reference subset uses disjoint-day estimates, not physical ground truth.

This independent comparator is inspired by population RV modelling but is not the implementation of \citet{Viviani2026}; the latter includes different prior and phase information. We therefore compare only the algorithms actually evaluated here.

\subsection{Pair-specific injection and noise calibration}\label{sec:injection}
For each pair, training residuals are estimated by three day-disjoint folds entirely outside the two targets. Residuals include measurement effects, astrophysical variability and model mismatch. The empirical day means are centered; residuals around individual day means describe within-day scatter. We use two illustrative noise processes: independent resampling of empirical day means, and a Gaussian correlated day process with covariance $s_d^2\exp(-|t_i-t_j|/10\,\mathrm{d})$, where $s_d$ is the training day-mean standard deviation. Within-day residuals are resampled in both cases. The two seasons receive independent noise realizations; the correlation time is a stress choice rather than an estimate from the data.

The simulations preserve the actual target observing phases and times. A common random phase shift in $[-0.03,0.03]$ cycles is applied to the reference curve. The second season is then injected with uniform gains of 0, 3.54, 5 and 10\%; controls include a 0.03-cycle phase-only change and a 10\% increase in harmonics above the fundamental. The latter changes morphology and is not a uniform displacement injection. Shared scenario noise enables controlled within-pair comparisons. For each method and noise setting, 512 zero-gain calibration draws determine the threshold $T=Q_{0.95}(|\hat\ell|\mid\ell=0)$. Separate 512 evaluation draws determine
\begin{equation}
 \widehat{\pi}(g)=\frac{1}{N_{\rm valid}}\sum_{j\,\rm valid}\mathbb{1}(|\hat\ell_j|>T),
 \label{eq:power}
\end{equation}
with $\ell=\ln(1+g)$ for uniform gain. At zero gain this measures null exceedance under the chosen simulation. All reported target evaluation and calibration draws were valid. These thresholds and powers are conditional on the fitted morphology, cadence and residual library; they are not calibrated observational $p$-values.

\subsection{Independent-donor stress and aggregation}
A separate population morphology library contains 41 star-era entries from 34 stars; 34 entries have at least 16 residual days. Donors are restricted to the target instrument era, exclude the target star and are divided deterministically into disjoint calibration and evaluation groups. Log-period kernel weights have width 0.55; each group must have effective sample size $(\sum w)^2/\sum w^2\geq3$. The target scale is the mean of its two observed local velocity amplitudes, making this experiment retrospective and conditional. Donor residuals are normalized and rescaled by that amplitude. Thirty-two phase/noise draws per donor and scenario are used for gains 0, 3.54 and 10\%; calibration uses a weighted null quantile and power uses the disjoint donors. The same local ridge fit is used. The donor experiment changes both reference truth and noise library relative to target-specific calibration, so it is not an isolated test of a single algorithmic factor.

We first take medians across a star's folds or pairs and then medians across stars. This gives each contributing star equal weight in descriptive summaries, not an independent-trials confidence interval. A matched sample is the intersection of target-supported and donor-supported pairs. We define an exploratory reliability gate requiring $\widehat\pi(0.0354)\geq0.80$ and $\widehat\pi(0)\leq0.10$ in both noise settings. The 80\% and 10\% cutoffs are operational choices, not physical or universal detection boundaries.

\section{Results}\label{sec:results}
\subsection{Conditional \texorpdfstring{$\delta$ Cephei}{Delta Cephei} displacement scale}
The single-gain archived HERMES order-8 ratio is 1.035340, while the two-band ratio is 1.033820. Across the four reference morphologies, the single-gain ratios range from 1.03352 to 1.03534 and the two-band ratios from 1.03123 to 1.03382. The two-band model changes the peak-to-peak velocity ratio more than the integrated displacement ratio. The combined HERMES stress median is 1.03543253, with archived lower and upper bounds 1.02275484 and 1.04680305 (Fig.~\ref{fig:case}; Table~\ref{tab:case}). Each stress configuration retains 1995 of 2000 requested draws. These ranges do not include all extraction, orbital and atmospheric systematics and must not be presented as a fully validated physical confidence interval.
\fig{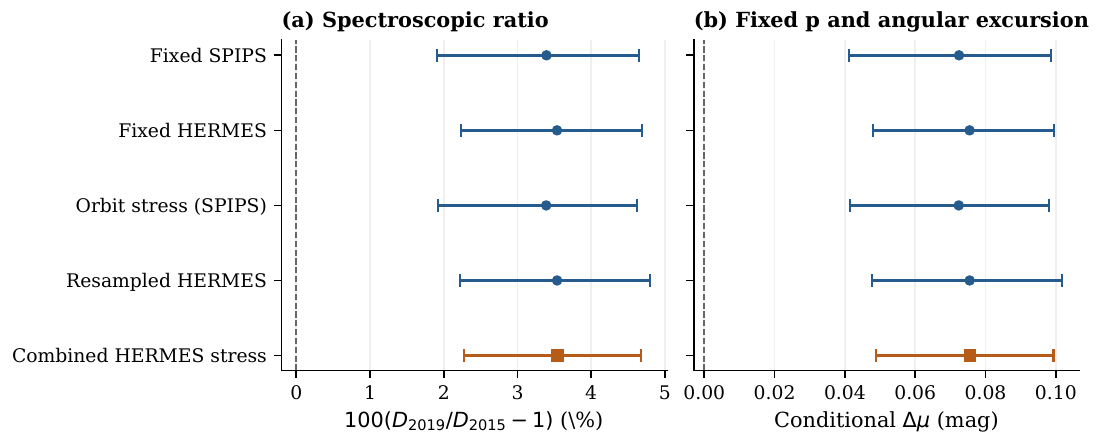}{Historical $\delta$ Cephei displacement ratio under five reference/stress configurations. Points and bars are the median and archived lower/upper bootstrap stress bounds. Right: conditional distance-modulus transformation at fixed projection factor and angular excursion. The historical reduction has unresolved source provenance.}{fig:case}
\begin{table}[!htbp]\centering\caption{Historical conditional displacement ratios and distance-modulus shifts. Each configuration requested 2000 draws.}\label{tab:case}\resizebox{\linewidth}{!}{\begin{tabular}{lrrrrr}
\toprule
Reference / stress & Valid draws & D ratio low & Median D ratio & D ratio high & Conditional modulus (mag) \\
\midrule
Fixed SPIPS & 1995 & 1.019 & 1.034 & 1.046 & 0.072 \\
Fixed HERMES & 1995 & 1.022 & 1.035 & 1.047 & 0.075 \\
Orbit stress (SPIPS) & 1995 & 1.019 & 1.034 & 1.046 & 0.072 \\
Resampled HERMES & 1995 & 1.022 & 1.035 & 1.048 & 0.075 \\
Combined HERMES stress & 1995 & 1.023 & 1.035 & 1.047 & 0.076 \\
\bottomrule
\end{tabular}
}\end{table}

At fixed $p$, the median ratio implies a 3.543\% larger physical excursion. At fixed physical excursion it instead requires $p_{2019}/p_{2015}=1/1.03543253\simeq0.96578$, a 3.42\% decrease. Holding both $p$ and angular excursion fixed gives $\delta\mu=+0.07561$ mag, with transformed stress bounds 0.04886--0.09932 mag. The fixed-physical-excursion and fixed-angular-excursion statements are alternative assumptions, not simultaneous independent constraints.

The archived angular transfer uses 12 CHARA nights in 2024--2025. Its common conditional angular excursion is 0.15114 mas; a 3.534\% difference would be about 0.00534 mas at that scale. The conditional registration problem has rank two for four unknowns. Alternative diameter reductions are correlated, and cross-night covariance is not established. For the single-gain fits, leave-night-out angular errors are approximately 0.0084, 0.0111 and 0.0095 mas for the three reductions, essentially unchanged between historical RV references. These observations cannot discriminate the 2015 and 2019 physical radius excursions. The toy disk-integration stress (Appendix~\ref{sec:appendix}; Fig.~\ref{fig:extraction}) further illustrates extraction sensitivity without identifying the actual instrumental cause.

\subsection{Held-out velocity reconstruction}
Figure~\ref{fig:rv} and Table~\ref{tab:rv} show the matched RV comparison. At the primary scale the median stellar RMSE is 0.49444~\kms\ for the same-star template and 0.96893~\kms\ for the independent PCA comparator, a descriptive relative reduction of 49.0\%. The median of the within-star differences is 0.18353~\kms; seven of 31 stars favor PCA. The two alternative PCA scales yield 0.99969 and 0.95938~\kms, respectively. Phase-search boundary fits number four, three and one among the 218 folds per scale. The benchmark supports the usefulness of a same-star morphology when it is available, not superiority over all population-template methods.
\fig{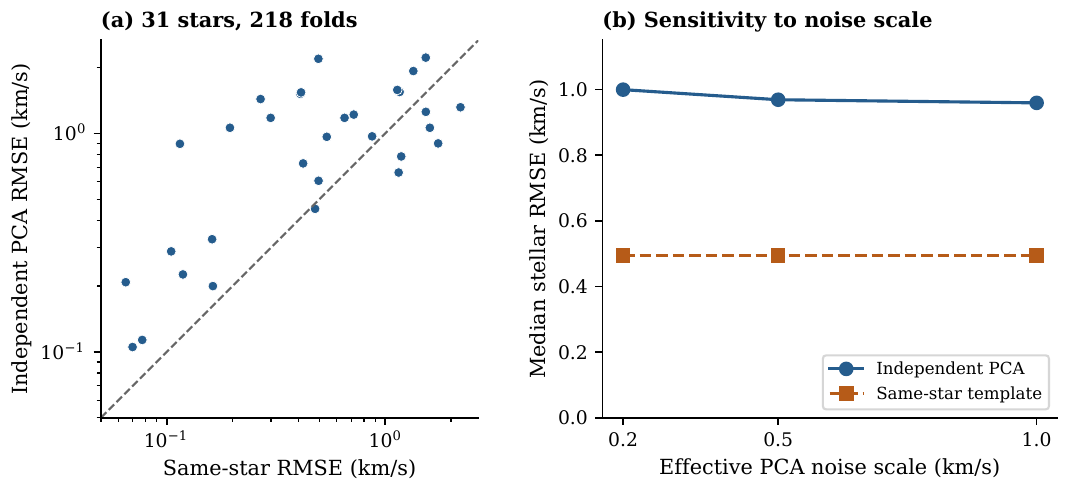}{Held-out-day RV reconstruction. (a) Median RMSE per star, at the primary 0.5~\kms\ PCA scale; points above equality favor same-star templates. (b) Median stellar RMSE at the three effective scales. Same 31 stars and 218 folds throughout.}{fig:rv}
\begin{table}[!htbp]\centering\caption{Matched reconstruction comparison. Values are medians of stellar medians; the paired difference is the median stellar PCA-minus-template error. Absolute log-displacement errors are expressed as percentages.}\label{tab:rv}\resizebox{\linewidth}{!}{\begin{tabular}{rlrrrrrr}
\toprule
Scale (km/s) & Metric & Stars & Folds & PCA & Same star & Paired diff. & PCA better \\
\midrule
0.200 & RV RMSE (km/s) & 31 & 218 & 1.000 & 0.494 & 0.196 & 8 \\
0.200 & $|\delta\ln D|$ (\%) & 4 & 13 & 0.278 & 0.389 & 0.102 & 1 \\
0.500 & RV RMSE (km/s) & 31 & 218 & 0.969 & 0.494 & 0.184 & 7 \\
0.500 & $|\delta\ln D|$ (\%) & 4 & 13 & 0.249 & 0.389 & 0.052 & 1 \\
1.000 & RV RMSE (km/s) & 31 & 218 & 0.959 & 0.494 & 0.240 & 7 \\
1.000 & $|\delta\ln D|$ (\%) & 4 & 13 & 0.558 & 0.389 & 0.279 & 2 \\
\bottomrule
\end{tabular}
}\end{table}
The disjoint displacement reference is restricted to four stars and 13 folds. At 0.5~\kms, the aggregate median absolute log error is 0.249\% for PCA and 0.389\% for the same-star template, yet the paired median difference favors the template and PCA is better in only one of four stars. This difference between aggregate and paired summaries illustrates the importance of retaining the comparison unit. We do not infer population-wide displacement superiority from these data.

\subsection{Target-specific detection power}
Of 74 candidate pairs, 34 from 14 stars meet the target-specific reference requirements. At the 3.54\% injected gain, median stellar power is 17.24\% (local) versus 40.43\% (template) under day resampling and 18.07\% versus 40.28\% under correlated stress. At 5\%, these values are 27.59\% versus 68.65\% and 30.03\% versus 67.09\%. At 10\%, the template reaches 99.37--99.66\% while the local fit reaches 71.97--76.37\%. Median zero-gain exceedances are approximately 5\% for both. The 3.54\% change remains below the median threshold of both methods in both noise settings. The threshold is a log ratio, so comparison to the injected percentage uses $100\ln(1.0354)=3.479\%$. Figure~\ref{fig:power} presents the tested uniform gains; the full controls are in Table~\ref{tab:power}.
\fig{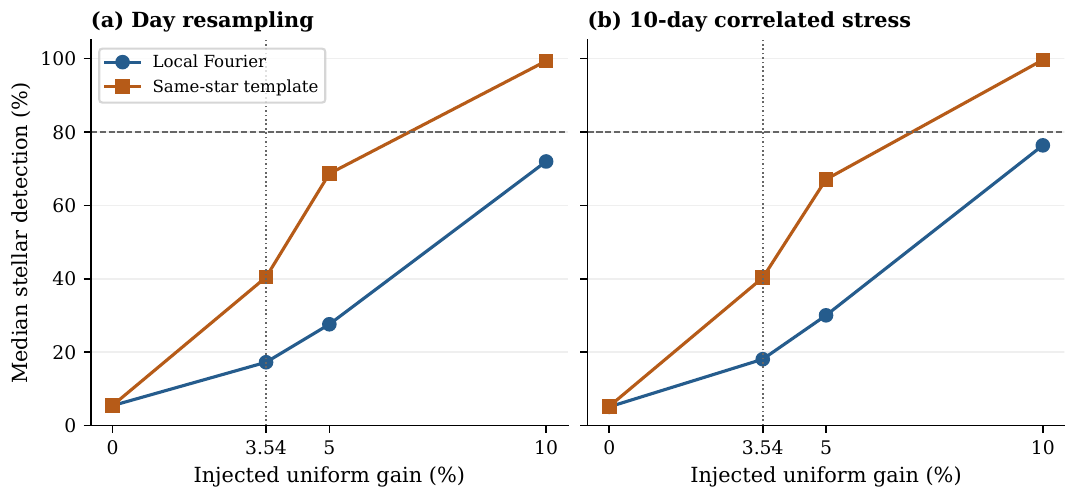}{Conditional detection fractions for 34 supported pairs (14 stars) under day-resampled and 10-day correlated noise. Points are medians of stellar medians. The horizontal 80\% line is the exploratory reliability criterion; curves connect tested gains only. Zero injection denotes null exceedance.}{fig:power}
The median threshold in log-percent units decreases from 7.527 to 4.412 with day resampling and from 6.460 to 4.102 with correlated noise when replacing local fits with a same-star template. Phase-only controls give roughly 5--6\% median exceedance. Higher-harmonic perturbations yield 5.6--9.2\% exceedance; they are shape misspecification tests rather than estimates of uniform-gain power. Fixed-shape fits may suppress genuine morphology changes, and the reduced threshold must be interpreted in that context.

\subsection{Donor calibration and common cohort}
The independent-donor experiment supports 49 pairs (29 stars), all in CORALIE14. At 3.54\% injected gain, median power is 20.69\% and 15.33\% for day-resampled and correlated noise, respectively; at 10\% it is 93.62\% and 91.09\%. These values cannot be directly ranked against target-supported results because the samples differ. On the matched 26 pairs from 12 stars, the template gives 33.50\% and 48.63\% power, local fits 25.29\% and 34.38\%, and donor-calibrated local fits 19.94\% and 16.35\% (Fig.~\ref{fig:matched}; Table~\ref{tab:matched}). Matched sample membership does not equalize truth or residual assumptions.
\fig{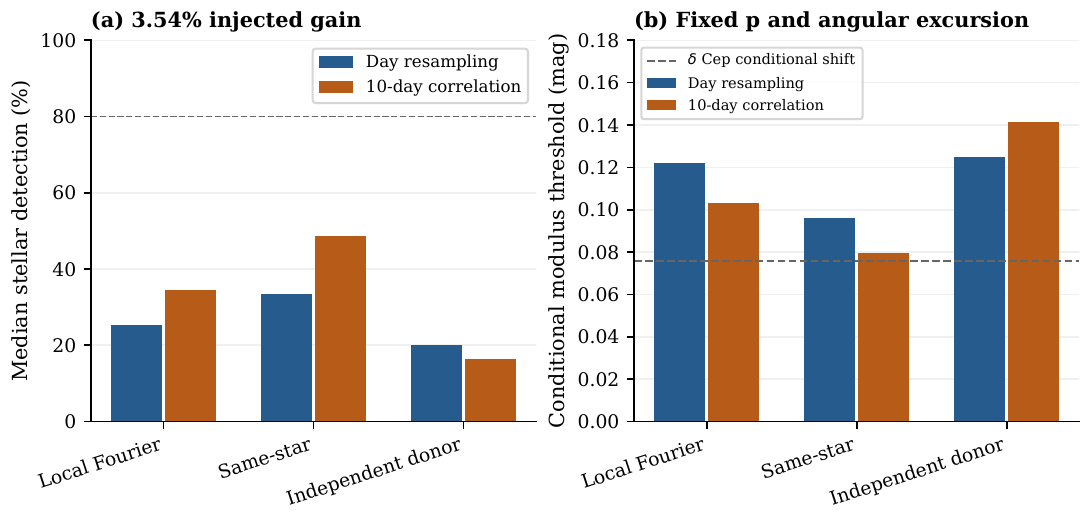}{Matched cohort of 26 seasonal pairs from 12 stars. (a) Detection of a 3.54\% injection. (b) Absolute log-displacement thresholds converted to conditional modulus units via Eq.~\eqref{eq:mu}. Dashed line: historical case-study median, not a measured distance change.}{fig:matched}
\begin{table}[!htbp]\centering\caption{Common-cohort power and conditional modulus systematics at 3.54\% injection. Thresholds are absolute log ratios, expressed in log-percent or magnitudes.}\label{tab:matched}\resizebox{\linewidth}{!}{\begin{tabular}{llrrrrrr}
\toprule
Noise & Method & Stars & Pairs & Power (\%) & $T$ (log \%) & Threshold (mag) & Modulus MedAE (mag) \\
\midrule
Day resampling & Local & 12 & 26 & 25.293 & 5.617 & 0.122 & 0.041 \\
Day resampling & Template & 12 & 26 & 33.496 & 4.415 & 0.096 & 0.034 \\
Day resampling & Donor & 12 & 26 & 19.940 & 5.743 & 0.125 & 0.036 \\
Correlated & Local & 12 & 26 & 34.375 & 4.752 & 0.103 & 0.035 \\
Correlated & Template & 12 & 26 & 48.633 & 3.654 & 0.079 & 0.026 \\
Correlated & Donor & 12 & 26 & 16.347 & 6.523 & 0.142 & 0.039 \\
\bottomrule
\end{tabular}
}\end{table}
The matched median conditional modulus threshold is 0.096 and 0.079 mag for the template compared with 0.122 and 0.103 mag locally, under day-resampled and correlated noise respectively. The donor values are 0.125 and 0.142 mag. All exceed the 0.07561 mag motivating conditional shift, although the correlated template threshold is close. The median absolute modulus reconstruction errors for the template are 0.034 and 0.026 mag; these are not threshold equivalents or uncertainty intervals for the actual star.

\subsection{Reliability gate and observed candidates}
The dual-noise gate retains 13/34 template pairs from three stars, nine local pairs from two stars, and six of 49 donor-supported pairs from three stars (Fig.~\ref{fig:gate}; Table~\ref{tab:gate}). Most supported pairs do not meet the criteria. The number of passing stars is much smaller than the number of passing pairs because pairs share observations and stellar morphology.
\fig{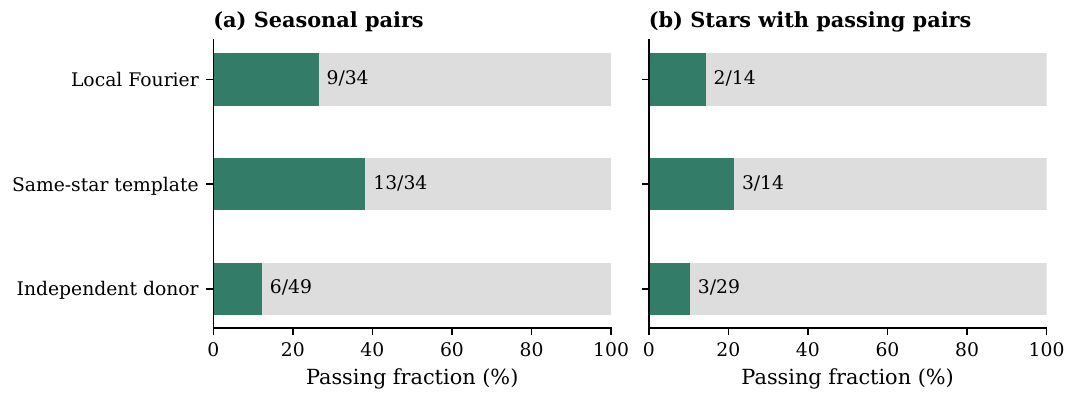}{Exploratory dual-noise gate: at least 80\% detection power and no more than 10\% null exceedance in both scenarios at the 3.54\% injection. Left: pair counts; right: stars with at least one passing pair. Different support sets apply. These are not counts of stars with detected physical modulation.}{fig:gate}
\begin{table}[!htbp]\centering\caption{Reliability-gate support and passing counts. Stars and pairs are reported separately.}\label{tab:gate}\resizebox{\linewidth}{!}{\begin{tabular}{lrrrr}
\toprule
Method & Supported pairs & Supported stars & Passing pairs & Passing stars \\
\midrule
Local Fourier & 34 & 14 & 9 & 2 \\
Same-star template & 34 & 14 & 13 & 3 \\
Independent donor & 49 & 29 & 6 & 3 \\
\bottomrule
\end{tabular}
}\end{table}
For the actual observed seasonal ratios, six local and eight template pairs exceed both target-calibrated thresholds; four donor pairs exceed both donor thresholds. Two QZ Nor comparisons (2015--2018 and 2019--2021, CORALIE14) exceed the corresponding thresholds in all three methods. Template log ratios are $-0.05828$ and $+0.03743$, respectively. This is an exploratory consistency flag, not multiplicity-adjusted evidence of intrinsic radius changes. QZ Nor's RV modulation has already been discussed by \citet{Anderson2014}; the present analysis is not an independent discovery of that effect.

\section{Discussion}
\subsection{Why velocity prediction and displacement recovery differ}
The template reduces effective degrees of freedom in sparsely sampled seasons, imposing a morphology estimated from independent target seasons. This can stabilize interpolation and integrated displacement. The local model allows more shape freedom, but its higher-harmonic coefficients can be poorly constrained by phase gaps. Because integration changes the harmonic weighting (Eq.~\ref{eq:integral}), the two metrics assess different features of a reconstruction. The four-star displacement-reference comparison is too small to resolve a general ranking, and the shared template cannot represent arbitrary shape changes. The appropriate choice depends on whether the scientific target is a stable-shape gain, general velocity morphology or a physical radius excursion.

Our comparison complements the population-based RV methods of \citet{Viviani2026} and photometry-conditioned reconstruction of \citet{Hocde2026}. Unlike a single-epoch RV-amplitude precision calculation, the detection statistic here is a ratio of integrated curves at two observing cadences, with an explicit conditional null calibration. A same-star template requires prior data of sufficient phase coverage and is not an alternative available for every sparsely sampled object. The results do not establish a universally optimal sample size or a performance ranking against the full VELOCE III pipeline.

\subsection{Physical and distance-scale interpretation}
A changing spectroscopic displacement may reflect pulsation, extraction, atmospheric velocity structure, projection-factor variability, orbital correction or a combination. At fixed distance, Eq.~\eqref{eq:degeneracy} permits trade-offs among angular excursion, $p$ and $D$. The illustrative modulus conversion quantifies the scale of a possible BW inference offset, not an observed distance bias for a population. Extrapolation to a distance ladder or a Hubble-constant shift would require a model for the distribution and correlation of such effects across the actual calibration sample. The present study provides no such population correction.

In practice, a historical discrepancy of a few percent should motivate matched extraction and contemporaneous angular and spectroscopic observations. A useful observation design would target phase coverage in both seasons and acquire independent training data to constrain the morphology and residual process. This recommendation follows from the conditional tests, not from a validated survey-wide cadence threshold.

\subsection{Limitations and reproducibility boundary}
The historical source reduction is incompletely archived; the Nardetto corrigendum and original orbital/extraction convention cannot be reconciled from the available files. The historical numerical results therefore remain conditional. Original line profiles were not remeasured. The two noise models are illustrative and do not exhaust real temporal covariance. Published phases and masks are retrospective, as is the target amplitude in donor scaling. Training residuals may contain real astrophysical variability. Support screens select a limited subset; modes were not available, and donor support does not extend beyond CORALIE14. Several pairs share stars and seasons, and repeated simulation draws are not independent stellar observations. The reliability gate and observed flags are exploratory, not a family-wise error-controlled detection test. No physical cause or evolutionary origin is inferred.

The publication figures and tables are regenerated from frozen derived tables. The VELOCE final campaign source and frozen inputs are retained for a computational rerun; the complete earlier historical raw-data-to-result workflow is not available. The reported output audit and checksums verify archived evidence and the derived-data regeneration, not a fresh independent rerun of every historical calculation.

\section{Conclusions}
We have quantified conditional recovery of small multi-epoch Cepheid spectroscopic displacement changes. The historical $\delta$ Cephei reduction motivates a 3.54\% injection, but its physical interpretation remains unresolved. Same-star templates improve median held-out RV prediction and conditional gain detection in the tested samples. At that injection amplitude, median stellar power remains below 50\% for the template in both noise scenarios, and the dual-noise reliability gate is satisfied by only a minority of supported pairs. The independent-donor stress confirms limited sensitivity on the common cohort, while differences in simulated truth and noise prevent a single-factor attribution. The modulus transformation identifies the scale of a possible conditional BW systematic without measuring a change in distance. These results support using explicit cadence- and morphology-dependent calibration before interpreting small seasonal displacement differences as physical stellar variability.

\section*{Data and code availability}
VELOCE DR1 version 2 is publicly available from \citet{VELOCEdata} at \url{https://doi.org/10.5281/zenodo.12818503} (CC BY 4.0). The figures and numerical tables required to reproduce the values reported in this article are included in the manuscript source package. The analysis scripts, frozen inputs and full derived-data archive are retained in the authors' research archive; a public repository identifier has not yet been assigned. The historical raw spectra and complete earlier reduction workflow are not available in the retained materials.
\section*{Acknowledgements}
We acknowledge the VELOCE collaboration for making its first data release available, and the authors of the published spectroscopic and interferometric studies used in the historical case analysis.

\clearpage
\appendix
\section{Supplementary sensitivity tests}\label{sec:appendix}
\renewcommand{\thefigure}{S\arabic{figure}}\setcounter{figure}{0}
\renewcommand{\thetable}{S\arabic{table}}\setcounter{table}{0}
\subsection{Extraction stress}
A controlled toy disk-integration grid explores Gaussian-estimator displacement changes relative to a reference linear limb-darkening coefficient of 0.6 and local Gaussian width of 8~\kms. The 25-cell grid spans ratios 0.96007--1.06187; the cell near the historical ratio is not a physical parameter estimate. The local Gaussian model is not calibrated to the actual HARPS-N cross-correlation functions, line masks or atmospheric structure. The experiment demonstrates sensitivity only; it cannot establish that actual line width or limb darkening changed between epochs.
\fig{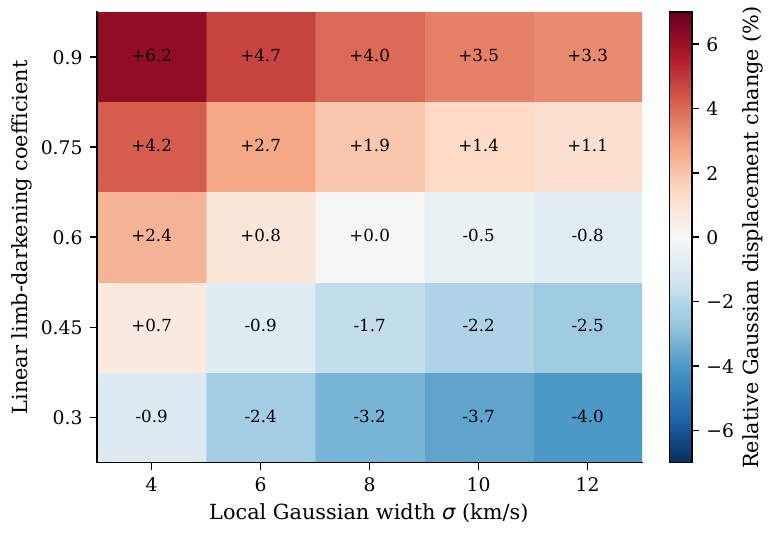}{Toy disk-integrated Gaussian-estimator displacement relative to the reference grid cell. Exploratory grid, not an instrument calibration or physical atmosphere fit.}{fig:extraction}
\subsection{Support and sampling sensitivity}
Independent donor eligibility is confined to CORALIE14. The dense-season thinning experiment uses matched splits at each retained-day count, with disjoint-day references. The contributing stars differ across sampling depths, so the curve is descriptive rather than a fixed-cohort causal estimate. Figure~\ref{fig:coverage} and Table~\ref{tab:coverage} summarize the eligible pairs. Figure~\ref{fig:thinning} compares fourth- and sixth-order regularized fits.
\fig{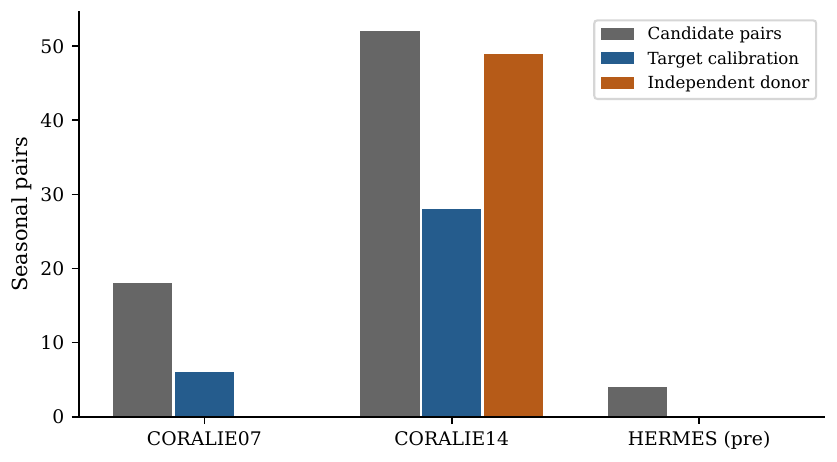}{Candidate and supported seasonal pairs by instrument era. Support indicates eligibility rather than physical detection.}{fig:coverage}
\begin{table}[!htbp]\centering\caption{Instrument-era eligibility. No independent donor-supported pair lies outside CORALIE14.}\label{tab:coverage}\resizebox{\linewidth}{!}{\begin{tabular}{lrrr}
\toprule
Instrument era & Candidate pairs & Target supported & Donor supported \\
\midrule
CORALIE07 & 18 & 6 & 0 \\
CORALIE14 & 52 & 28 & 49 \\
HERMES (pre) & 4 & 0 & 0 \\
\bottomrule
\end{tabular}
}\end{table}
\fig{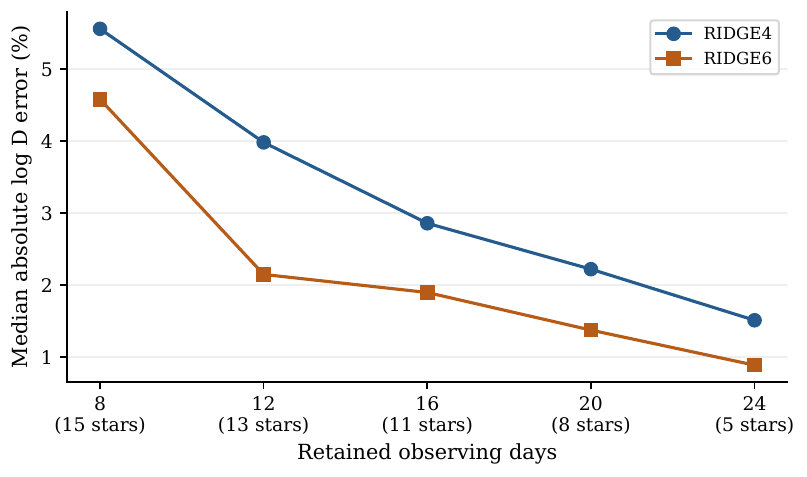}{Median stellar absolute log-displacement error for matched fourth- and sixth-order regularized fits at each retained observing-day count. The number of contributing stars changes with sampling depth.}{fig:thinning}
\begin{table}[!htbp]\centering\caption{Full target-specific conditional injection and stress summaries. Values are medians of stellar medians. The higher-harmonic and phase-only cases are stress controls, not uniform gains.}\label{tab:power}\resizebox{\linewidth}{!}{\begin{tabular}{lllrrrr}
\toprule
Noise & Method & Scenario & Threshold (log \%) & Detection (\%) & Median abs. log error (\%) & Stars \\
\midrule
Correlated & Local & 10\% & 6.460 & 76.367 & 2.288 & 14 \\
Correlated & Local & 3.54\% & 6.460 & 18.066 & 2.320 & 14 \\
Correlated & Local & 5\% & 6.460 & 30.029 & 2.310 & 14 \\
Correlated & Local & Higher harmonics & 6.460 & 5.566 & 2.339 & 14 \\
Correlated & Local & Phase only & 6.460 & 5.615 & 2.634 & 14 \\
Correlated & Local & Zero gain & 6.460 & 5.078 & 2.365 & 14 \\
Correlated & Template & 10\% & 4.102 & 99.658 & 1.303 & 14 \\
Correlated & Template & 3.54\% & 4.102 & 40.283 & 1.356 & 14 \\
Correlated & Template & 5\% & 4.102 & 67.090 & 1.340 & 14 \\
Correlated & Template & Higher harmonics & 4.102 & 7.324 & 1.486 & 14 \\
Correlated & Template & Phase only & 4.102 & 5.566 & 1.353 & 14 \\
Correlated & Template & Zero gain & 4.102 & 5.225 & 1.387 & 14 \\
Day & Local & 10\% & 7.527 & 71.973 & 2.647 & 14 \\
Day & Local & 3.54\% & 7.527 & 17.236 & 2.653 & 14 \\
Day & Local & 5\% & 7.527 & 27.588 & 2.656 & 14 \\
Day & Local & Higher harmonics & 7.527 & 5.664 & 2.754 & 14 \\
Day & Local & Phase only & 7.527 & 5.322 & 2.637 & 14 \\
Day & Local & Zero gain & 7.527 & 5.420 & 2.662 & 14 \\
Day & Template & 10\% & 4.412 & 99.365 & 1.552 & 14 \\
Day & Template & 3.54\% & 4.412 & 40.430 & 1.587 & 14 \\
Day & Template & 5\% & 4.412 & 68.652 & 1.576 & 14 \\
Day & Template & Higher harmonics & 4.412 & 9.229 & 1.633 & 14 \\
Day & Template & Phase only & 4.412 & 5.664 & 1.592 & 14 \\
Day & Template & Zero gain & 4.412 & 5.469 & 1.603 & 14 \\
\bottomrule
\end{tabular}
}\end{table}
\clearpage
\bibliographystyle{plainnat}
\bibliography{main}
\end{document}